\documentclass[pdflatex,sn-basic]{sn-jnl}
\ifdefined\pdfminorversion\pdfminorversion=7\relax\fi

\usepackage{graphicx}
\usepackage{amsmath,amssymb}
\usepackage{etoolbox}%
\usepackage{xspace}%
\usepackage{booktabs}
\usepackage{array}
\usepackage{tabularx}
\input glyphtounicode.tex\relax
\providecommand{\doi}[1]{%
  \hspace{0pt plus 1fil}\penalty100\hspace{0pt plus -1fil}%
  \url{https://doi.org/#1}}
\usepackage{tcolorbox}
\tcbuselibrary{breakable}
\usepackage{array,tabularx,booktabs,makecell}
\usepackage{colortbl}
\usepackage{placeins,xurl}
\tcbuselibrary{skins}

\definecolor{CTIInk}{HTML}{15445E}
\definecolor{CTIBlue}{HTML}{23618C}
\definecolor{CTIAmber}{HTML}{9C4718}
\definecolor{CTITeal}{HTML}{5271AE}
\definecolor{CTISlate}{HTML}{667583}
\definecolor{CTIHeader}{HTML}{E0F3F8}
\definecolor{CTITableInk}{HTML}{1F2933}
\definecolor{cetiMuted}{HTML}{5B6470}
\definecolor{cetiAccent}{HTML}{2B4C7E}
\definecolor{CTIGrid}{HTML}{B8BFC7}
\definecolor{CTIGroupGrid}{HTML}{E5E7EB}
\newcolumntype{Z}{>{\centering\arraybackslash}X}
\newcolumntype{Y}{>{\raggedright\arraybackslash}X}
\newcolumntype{N}{>{\raggedleft\arraybackslash}X}
\newcommand{\displayheader}{}
\definecolor{CTILunaBand}{HTML}{E0F3F8}
\definecolor{CTISolBand}{HTML}{FAEBD7}
\definecolor{CTIAstraBand}{HTML}{F0E7F5}

\newcommand{\condControl}{\textcolor{CTISlate}{\textbf{Anchor-only}}}
\newcommand{\condFreeChat}{\textcolor{CTIBlue}{\textbf{FreeChat-2}}}
\newcommand{\condRecordsOne}{\textcolor{CTIAmber}{\textbf{Records-1}}}
\newcommand{\condRecordsTwo}{\textcolor{CTITeal}{\textbf{Records-2}}}

\tcbset{ceti editorial box/.style={
  enhanced,frame hidden,colback=white,colbacktitle=white,coltitle=cetiAccent,
  fonttitle=\bfseries,titlerule=0pt,sharp corners,boxrule=0pt,
  left=9pt,right=9pt,top=5pt,bottom=6pt,toptitle=5pt,bottomtitle=1pt,
  before skip=8pt,after skip=8pt,
  borderline west={1pt}{0pt}{cetiAccent}
}}
\newtcolorbox{runningexample}[1]{ceti editorial box,breakable,title={#1},
  title after break={#1 (continued)}}
\newtcolorbox{rqanswerbox}{colframe=black!65, colback=gray!4, boxrule=0.6pt, arc=1pt, left=4pt, right=4pt, top=3pt, bottom=3pt}

\newtcolorbox{casecard}[2]{
  breakable,
  colback=white,colframe=#2,colbacktitle=#2!8,coltitle=#2,
  title={#1},fonttitle=\bfseries,
  boxrule=0.6pt,leftrule=2.4pt,arc=2mm,
  left=11pt,right=11pt,top=9pt,bottom=9pt,
  before skip=10pt,after skip=10pt,
  title after break={#1 (continued)}
}
\newcommand{\cetiBodyLayout}{%
  \renewcommand{\topfraction}{0.88}%
  \renewcommand{\bottomfraction}{0.80}%
  \renewcommand{\textfraction}{0.10}%
  \renewcommand{\floatpagefraction}{0.78}%
  \setcounter{topnumber}{3}%
  \setcounter{bottomnumber}{2}%
  \setcounter{totalnumber}{4}%
  \setlength{\textfloatsep}{12pt plus 2pt minus 2pt}%
  \setlength{\floatsep}{10pt plus 2pt minus 2pt}%
  \setlength{\intextsep}{12pt plus 2pt minus 2pt}%
  \setlength{\abovecaptionskip}{5pt}%
  \setlength{\belowcaptionskip}{5pt}%
  \raggedbottom
  \hypersetup{bookmarksdepth=3}%
  \cetiRunInHeadings
}

\makeatletter
\newcommand{\cetiRunInHeadings}{%
  \renewcommand{\paragraph}[1]{\@startsection{paragraph}{4}{\z@}%
    {-6pt plus -2pt minus -1pt}{-0.6em}{\normalfont\bfseries\itshape}*{##1}}}
\newcommand{\cetiRuleColor}{%
  \ifdim\@thisrulewidth=\heavyrulewidth \color{CTITableInk}%
  \else\ifdim\@thisrulewidth=\lightrulewidth \color{CTIGrid}%
  \else \color{CTIGroupGrid}\fi\fi}
\patchcmd{\@BTnormal}{\CT@arc@}{\cetiRuleColor}{}{}
\patchcmd{\@cmidrulea}{\CT@arc@}{\color{CTIGrid}}{}{}
\patchcmd{\@cmidruleb}{\CT@arc@}{\color{CTIGrid}}{}{}
\newcommand{\cetiCompactTable}{%
  \renewcommand{\TPTminimum}{\linewidth}%
  \patchcmd{\TPT@measurement}{\box\@tempboxb}%
    {\hbox to \hsize{\hfil\box\@tempboxb\hfil}}{}{}}
\makeatother
\renewcommand{\tablebodyfont}{\normalfont\sffamily\fontsize{8.5bp}{10.5bp}\selectfont\color{CTITableInk}}
\newcommand{\cetiTableStyle}{%
  \tablebodyfont
  \renewcommand{\arraystretch}{1.08}%
  \setlength{\tabcolsep}{4.5pt}%
  \setlength{\heavyrulewidth}{0.90pt}%
  \setlength{\lightrulewidth}{0.65pt}%
  \setlength{\cmidrulewidth}{0.65pt}%
  \setlength{\aboverulesep}{3pt}%
  \setlength{\belowrulesep}{3pt}}
\AtBeginEnvironment{table}{\cetiTableStyle}
\AtBeginEnvironment{longtable}{\cetiTableStyle}
\newcommand{\cetiGroupRule}{\specialrule{0.45pt}{0pt}{3pt}}

\AtBeginDocument{%
  }
\providecommand{\Description}[2][]{}

\usepackage{ifthen}
\usepackage{xcolor}
\begin{document}

\title[Intent Debt Paid, Cognitive Debt Remains]{Intent Debt Paid, Cognitive Debt Remains: An Empirical Study of Developer Understanding and Intent Traceability in Pre-Coding Review for LLM Coding Agents}

\author[1]{\fnm{Haotian} \sur{Liu}}\email{haotianliu.me@gmail.com}
\author[2]{\fnm{Mingyue} \sur{Zhang}}\email{myzhangswu@swu.edu.cn}
\author[3]{\fnm{Nianyu} \sur{Li}}\email{li\_nianyu@pku.edu.cn}
\author*[4]{\fnm{Jialong} \sur{Li}}\email{lijialong@fuji.waseda.jp}

\affil[1]{\orgname{Xiamen University}, \orgaddress{\city{Xiamen}, \country{China}}}
\affil[2]{\orgname{Southwest University}, \orgaddress{\city{Chongqing}, \country{China}}}
\affil[3]{\orgname{Zhongguancun Lab}, \orgaddress{\city{Beijing}, \country{China}}}
\affil[4]{\orgname{Waseda University}, \orgaddress{\city{Tokyo}, \country{Japan}}}

\abstract{%
\begingroup
\csname c@secnumdepth\endcsname=1\relax
\paragraph{Context} Before coding begins, developers can review an agent's account of the task and make implicit requirements explicit.
\paragraph{Objective} We examine which gaps persist in the account (intent debt) and in developers' understanding (cognitive debt). We trace requests into patches and tests.
\paragraph{Method} Twenty-four participants each reviewed accounts of three tasks, presented as prose or source-linked constraints. We compared answers before and after review, examined account revisions, and analyzed 504 coding attempts across ten tasks and three models.
\paragraph{Results} Developers flagged missing, incomplete, or contradictory statements in 48 notes or edits. In 37 cases, the next account stated the requested constraint in full. After two rounds of source-linked review, accounts fully stated 70 of 72 assessed constraints. Mean accuracy in this group rose from 51.4\% to 83.3\%. Participants answered 11 item pairs incorrectly twice, although the accounts fully stated the relevant rule for ten. Mean confidence on these 11 pairs rose from 31.2\% to 55.6\%. Initial and final patches received the same verdict in 109 of 123 request--model comparisons. Task criteria exactly matched 20 of 24 core behaviors and four of 25 boundary conditions.
\paragraph{Conclusions} Developers still misapplied rules that the accounts stated in full. A reviewer can compare the developer's prediction for a specific call with the written rule and the patch's behavior.
\endgroup
}

\makeatletter
\patchcmd{\@maketitle}{\vskip21pt}{\vskip8pt}{}{}
\patchcmd{\@maketitle}{\vskip20pt\nointerlineskip}{\vskip10pt\nointerlineskip}{}{}
\patchcmd{\@maketitle}{\global\punctcount\aucount\vskip20pt}{\global\punctcount\aucount\vskip12pt}{}{}
\patchcmd{\@maketitle}{\removelastskip\vskip24pt}{\removelastskip\vskip10pt}{}{}
\patchcmd{\@maketitle}{\removelastskip\vskip24pt}{\removelastskip\vskip10pt}{}{}
\patchcmd{\@maketitle}{\removelastskip\vskip36pt}{\removelastskip\vskip16pt}{}{}
\renewcommand{\Titlefont}{\normalfont\fontsize{16bp}{19bp}\selectfont\centering}
\renewcommand{\Authorfont}{\normalfont\fontsize{11bp}{13bp}\selectfont\boldmath\centering}
\renewcommand{\addressfont}{\normalfont\fontsize{10bp}{12bp}\selectfont\centering}
\renewcommand{\abstractfont}{\normalfont\unboldmath\fontsize{9bp}{10.5bp}\selectfont
  \leftskip=0pt\rightskip=0pt\parfillskip=0pt plus 1fil}
\patchcmd{\keywordfont}{\leftskip=24pt\rightskip=24pt plus0.5fill}%
  {\leftskip=0pt\rightskip=0pt plus 1fil}{}{}
\makeatother
\maketitle
\cetiBodyLayout

\clearpage
\section{Introduction}
\label{sec:intro}

Coding agents built on large language models (LLMs) are spreading rapidly in open-source software development~\citep{zhang2026dilution}, and generative AI tools are entering industrial software engineering~\citep{felder2026adoption}. Given a task, an agent can edit a repository and run its tests with little further input~\citep{sweagent2024}. Because agents make mistakes and fail in new ways, human oversight becomes central to working with them~\citep{dhanorkar2026oversight}. Timing also matters: agents often implement changes before developers have fully stated their requirements, and requirements that arrive afterward are followed by rework of agent-written code~\citep{jiang2027firstedit}. Reviewing the agent's account of the task before it writes any code, which we call pre-coding review, is one form of such oversight, and it lets developers state their requirements up front.

However, the agent and the developer work from different sources. A coding agent works from a written account of the task and the repository it can inspect, whereas a developer draws on an understanding of why the program behaves as it does and how it should change~\citep{naur1985theory,latoza2006mentalmodels,maalej2014programcomprehension}. That understanding may include constraints the account leaves implicit, and conversely, the account may state constraints that the developer has not understood. \citet{storey2026intentdebt} calls the first gap intent debt and the second cognitive debt. Reviewing the account can pay down intent debt, because the developer can revise what the account states. Whether reading a complete account also pays down cognitive debt, however, is a separate question.

Beyond the two debts that arise during review, intent must also survive what follows: the agent may implement a stated constraint incorrectly, and a test may exercise only one of several relevant ways to invoke the changed code. Intent thus passes along a chain of four links. During review, the account informs the developer's understanding, and the developer's requests revise the account. After review, the account guides the patch, and the tests check the patch. Intent can change or be lost at each link. Existing tools support developer input at particular points along this chain: before coding, developers can judge proposed tests, answer clarification questions, or revise design decisions~\citep{fakhoury2024ticoder,mu2024clarifygpt,zamfirescu2025pail,kasibatla2026aporia}, and after generation, they can edit descriptions linked to code~\citep{di2025ping,tang2026naturaledit}. However, whichever tool is used, an overall score for the resulting patch leaves open whether the developer understood the constraints that the account states, which of the developer's requests survived revision, which the agent implemented, and which the tests could detect.

Moreover, evidence on the two debts is so far limited to a conceptual account~\citep{storey2026intentdebt} and, for cognitive debt, practitioners' reports~\citep{tavantzis2026debt}. This study therefore examines both debts empirically and follows the intent that the account states into the patch and the tests, with one research question for each link. RQ1 asks how developers' understanding changes during review (cognitive debt), and RQ2 asks how the next account responds to developers' requests (intent debt). RQ3 asks where patch behavior departs from the account, and RQ4 asks which requested behaviors are exercised by the task criteria, the executable tests that score each task.

To this end, we conducted a controlled experiment in which 24 participants reviewed an agent's account of feature tasks from FEA-Bench~\citep{feabench2025} before coding, either as prose over two rounds or as source-linked constraints called Records over one or two rounds. We measured their understanding with parallel items before and after review and followed each request into the next account. Three coding models then generated patches from the successive accounts, and we checked the requested behaviors on these patches against the task criteria and with focused probes. Our results show that review largely paid down intent debt, but cognitive debt remained. The next account fulfilled 51 of 62 review notes or Record operations that contained requests, and after two rounds of source-linked review, the final accounts fully stated 70 of 72 task constraints (RQ2). Yet participants who completed these two rounds answered 11 item pairs incorrectly both before and after review. For 10 of them, the final account stated the relevant constraint in full, and mean confidence on these pairs rose from 31.2\% to 55.6\% (RQ1). Patches generated from the initial and final accounts gave the same verdict on a requested behavior in 109 of 123 comparisons across 41 behaviors and three models. Patches also supplied details that the account omitted and failed requirements that it stated (RQ3). Of the requested behaviors, the task criteria exactly matched 20 of 24 core behaviors but only four of 25 boundary conditions (RQ4).

Taken together, a complete account does not guarantee that the developer has understood it, and a passing task criterion does not guarantee that a requested behavior was checked. Consequently, tools and evaluations need to check each link separately: they can ask developers to predict the result of a concrete call for each constraint they review, follow requests into the patches generated from each account version, and run the calls that developers requested.

The remainder of this paper is organized as follows. Section~\ref{sec:background} reviews related work. Section~\ref{sec:evaluation} describes the study design, and Section~\ref{subsec:results} reports the results for RQ1--RQ4. Section~\ref{subsec:discussion} discusses the findings and their implications, Section~\ref{subsec:threats_validity} addresses threats to validity, and Section~\ref{sec:conclusion} concludes.
\section{Background and Related Work}
\label{sec:background}

The three subsections follow the chain that this study traces. Section~\ref{subsec:understanding_rw} reviews work that separates developers' understanding from task outcomes. Section~\ref{subsec:agentic_collaboration} reviews how developers express constraints to coding tools before implementation, and Section~\ref{subsec:repository_task_knowledge} reviews work that links requirements and intent to code and tests.

\subsection{Understanding a Change and Judging Its Explanation}
\label{subsec:understanding_rw}
Naur treats programming as theory building: the programmer's understanding supports explanation, modification, and adaptation of the program~\citep{naur1985theory}. Repository documents can support this work, while the theory resides in people who understand the program's relation to its domain. Storey's conceptual account distinguishes cognitive debt from intent debt and argues for preserving understanding and explicit goals, constraints, and rationale in AI-assisted development~\citep{storey2026intentdebt}. In a review of 76 grey literature sources, \citet{tavantzis2026debt} found that practitioners described gaps in understanding even when tests passed. Storey's distinction motivates separate measures of developer understanding and of constraints expressed in the task account.

Judging an explanation, completing a task, and understanding the resulting program are distinct outcomes~\citep{liao2021hcxai,hoffman2023ess}. Studies of AI-assisted coding have assessed skill acquisition with unfamiliar libraries and the ability to explain or extend generated programs~\citep{shen2026skillformation,balepur2026impaired}. In a study with 15 graduate students, Qiao et al. found better performance with Copilot on brownfield tasks without a corresponding overall improvement in comprehension~\citep{qiao2026faster}. We examine this distinction before implementation, when a developer can still revise the account that will guide the patch.

\subsection{How Developers Express Constraints Before Coding}
\label{subsec:agentic_collaboration}
\label{subsec:cognitive_intent_gaps}
\label{subsec:cti_artifacts}
\label{subsec:oversight}

Developers oversee agents before, during, and after execution~\citep{dhanorkar2026oversight,zhang2026dilution,mao2026oversightreq}. They form expectations about suggestions, configure the tools, and decide how to validate the result~\citep{wang2024trust}. Corrections in IDE and command-line sessions reveal some of the points at which expectations and agent behavior diverge~\citep{tang2026agentmisalignment,jiang2027firstedit}. Live programming environments such as LEAP let developers inspect runtime values while making those judgments~\citep{ferdowsi2024leap}. This study focuses on oversight before execution.

Before coding, a developer first has to assemble the constraints of a change. Developers reconstruct the requirements of a change from code, tests, documentation, and past decisions~\citep{latoza2006mentalmodels,maalej2014programcomprehension,tao2012changeunderstanding}. Requirements also emerge in discussions, as in pull requests about non-functional requirements in the Spring ecosystem~\citep{oliveira2024nfr}. Finding the relevant context is a central part of maintenance~\citep{kersten2005mylar,kersten2006taskcontext,ko2006information,sillito2006questions}, and practitioners report that coding tools struggle with it. In interviews with 18 practitioners and a survey of 109 developers, \citet{felder2026adoption} found that 51\% of survey respondents rated the tools' inability to grasp the full project context as a severe integration challenge. Generation systems can supply some of that context through code reuse, inlining, and targeted retrieval~\citep{zhong2023a3codgen,inlinecoder2025,aligncoder2026}. The Records in our study tie each proposed constraint to such context so that a developer can check it.

Developers also choose how much detail to give an agent~\citep{liu2023abstractionmatching,tang2026programmingbychat}. They explore alternatives, check suggestions, and edit intermediate work~\citep{barke2023groundedcopilot,liang2024survey,chen2026codewithme,mozannar2025hax,mozannar2024cups}. Table~\ref{tab:cti_capabilities} compares the objects they can inspect. TiCoder elicits judgments about candidate tests, whereas ClarifyGPT asks developers to resolve ambiguities~\citep{fakhoury2024ticoder,mu2024clarifygpt}. Both combine participant studies with separate evaluations using idealized or simulated feedback. Clarification benchmarks likewise examine information missing from task descriptions~\citep{li2023clarification,wu2025humanevalcomm}.

Pail records questions and alternatives during design exploration~\citep{zamfirescu2025pail}. Vibe-GUIDE gives developers a graph of functional modules to inspect as a project evolves. Its evaluation compared project comprehension and task performance with a chat interface across three successive tasks~\citep{chou2026vibe}. Aporia links individual decisions to code and tests and compares developers' mental models with the resulting code~\citep{kasibatla2026aporia}. Our study complements these approaches by following individual requests through successive accounts, the patches generated from them, and the tests.

\subsection{Tracing Requirements into Code and Tests}
\label{subsec:repository_task_knowledge}
Design rationale and requirements traceability preserve relationships between decisions and software artifacts~\citep{potts1988recording,jansen2005architecturedecisions,tyree2005architecturedecisions,gotel1994traceability,wang2026aegis}. NaturalEdit and PInG let developers edit code-linked summaries and comments. Verifiable literate programming uses derived documentation to guide checking and repair~\citep{tang2026naturaledit,di2025ping,yuan2026vlp}. After generation, ARCTIC reconstructs intent from interaction context and metadata to identify regions of a diff that merit inspection~\citep{maddila2026arctic}. Most of these tools connect intent and code after generation. We instead start from a request made before generation and follow it to the code and to the tests that check it.

Closer to our setting, \citet{palomba2026intent} propose retaining versions of developer intent and checking agents' actions against them. In SWE-Interact, a simulated user reveals requirements in stages as the agent edits the repository~\citep{raghavendra2026sweinteract}. Generating a separate patch from each account version that developers reviewed lets us check whether a behavior was already present before a developer requested it.

Finding a plausible link and assessing the support it provides are separate tasks~\citep{hayes2006tracing,sundaram2010traceability}. A test can reach the relevant code without exercising the input a developer specified. We apply this distinction to tests by comparing the call in an existing test with the developer's request and by running a focused check on the same patch.

\begin{table}[tbp]
\centering
\caption{Reviewable artifacts and the use of developer input in interactive coding workflows. The last row describes the review workflow through which this study observes the chain.}
\label{tab:cti_capabilities}
\begin{tabularx}{\linewidth}{@{}>{\raggedright\arraybackslash}p{0.33\linewidth}>{\raggedright\arraybackslash}p{0.24\linewidth}Y@{}}
\toprule
\displayheader
\textbf{Approach} & \textbf{Reviewable object} & \textbf{Developer input and its use} \\
\midrule
TiCoder \mbox{\citep{fakhoury2024ticoder}} & Candidate behavioral tests & Judge expected outcomes; prune or rank candidate programs \\
\addlinespace[2pt]
ClarifyGPT \mbox{\citep{mu2024clarifygpt}} & Requirements and clarification questions & Answer questions; refined requirements condition generation \\
\addlinespace[2pt]
Pail \mbox{\citep{zamfirescu2025pail}} & Design questions, requirements, decisions, and alternatives & Explore and revise design choices across prototype iterations \\
\addlinespace[2pt]
Aporia \mbox{\citep{kasibatla2026aporia}} & Persistent decisions, code links, and decision tests & Elicit and revise goals and choices; decisions guide implementation and verification \\
\addlinespace[2pt]
NaturalEdit \mbox{\citep{tang2026naturaledit}} & Adaptive natural-language code summaries & Refine summaries and proposed changes; propagate edits to code \\
\addlinespace[2pt]
PInG \mbox{\citep{di2025ping}} & Comments associated with generated code & Edit comments; contextual feedback guides subsequent generation \\
\addlinespace[2pt]
VLP \mbox{\citep{yuan2026vlp}} & Documentation derived from generated code & Validate semantics; documentation guides checks and repair \\
\addlinespace[2pt]
ARCTIC \mbox{\citep{maddila2026arctic}} & Inferred intent, drift, and highlighted diff regions & Inspect a generated change using intent-aware review support \\
\addlinespace[2pt]
Source-linked review (this study) & Individual task constraints linked to repository passages & Revise, remove, or add before implementation; we trace requests into revised accounts and, where available, patches and tests \\
\bottomrule
\end{tabularx}
\end{table}
\section{Study Design}
\label{sec:evaluation}
\label{subsec:research_questions}

The study addresses the following four research questions:
\begin{itemize}
    \item \textbf{RQ1 (Understanding):} How do developers' understanding and confidence change during review? How do developers rate the final account, and how do their answers relate to the constraints it states?
    \item \textbf{RQ2 (Requests and Account Revision):} What changes do developers request, how do those requests relate to task and repository requirements, and how does the next account respond?
    \item \textbf{RQ3 (Implementation):} Where does patch behavior depart from developers' answers and the task account, and when does it change relative to a request?
    \item \textbf{RQ4 (Test Coverage):} Which requested behaviors do the task criteria exercise, and what failures appear when we run the requested calls on the same patches?
\end{itemize}

We assigned eight participants to each of three workflows. Each participant reviewed three cases and rated the final account for each case. Across 72 participant--case interactions, we collected 432 PRE/POST item responses. For the coding experiment, we paired each Records-2 participant with a FreeChat-2 participant on the same task schedule. Each of the eight pairs contributed three cases, giving 24 source blocks. Three models each ran on seven inputs per block, for a total of 504 coding attempts.

\begin{table}[tbp]
\centering
\caption{Evidence for the four links in pre-coding review and subsequent testing.}
\label{tab:empirical_constructs}
\begin{tabularx}{\linewidth}{@{}lYY@{}}
\toprule
\textbf{Link} & \textbf{Evidence} & \textbf{Comparison}\\\midrule
\makecell[tl]{\textbf{RQ1} Understanding\\and account\\\textit{Cognitive debt}} & PRE and POST answers paired by participant and constraint & Whether the final account stated the same constraint in full\\
\addlinespace[4pt]
\makecell[tl]{\textbf{RQ2} Request\\and account\\\textit{Intent debt}} & A developer's note or edit on a specific account version & How the next account expressed the requested change\\
\addlinespace[4pt]
\makecell[tl]{\textbf{RQ3} Account\\and patch} & Patches generated from successive accounts & Whether each patch satisfied the request under the same check\\
\addlinespace[4pt]
\makecell[tl]{\textbf{RQ4} Patch\\and tests} & The call and assertion in a task criterion & A probe using the requested input on the same patch\\
\bottomrule
\end{tabularx}
\end{table}

Table~\ref{tab:empirical_constructs} lists the evidence for each of the four links. We follow two kinds of evidence, because a participant can answer an assessment item without ever discussing it and can request a behavior outside the assessment. For a constraint assessed before and after review, we compare the participant's answers with the constraint's coverage in the final account and with checks on patches from the same case. For an explicit request, we start with the developer's words or edit, inspect the next account, and follow the requested behavior into the patch where a coding run is available.

\subsection{Review Workflows}
\label{sec:ceti}
\label{subsec:design_requirements}
\label{subsec:ceti_overview}
\label{subsec:admission_presentation}
\label{subsec:candidate_records}
\label{subsec:developer_adjudication}
\label{subsec:action_continuity}

\begin{figure}[tbp]
\centering
\includegraphics[width=\linewidth]{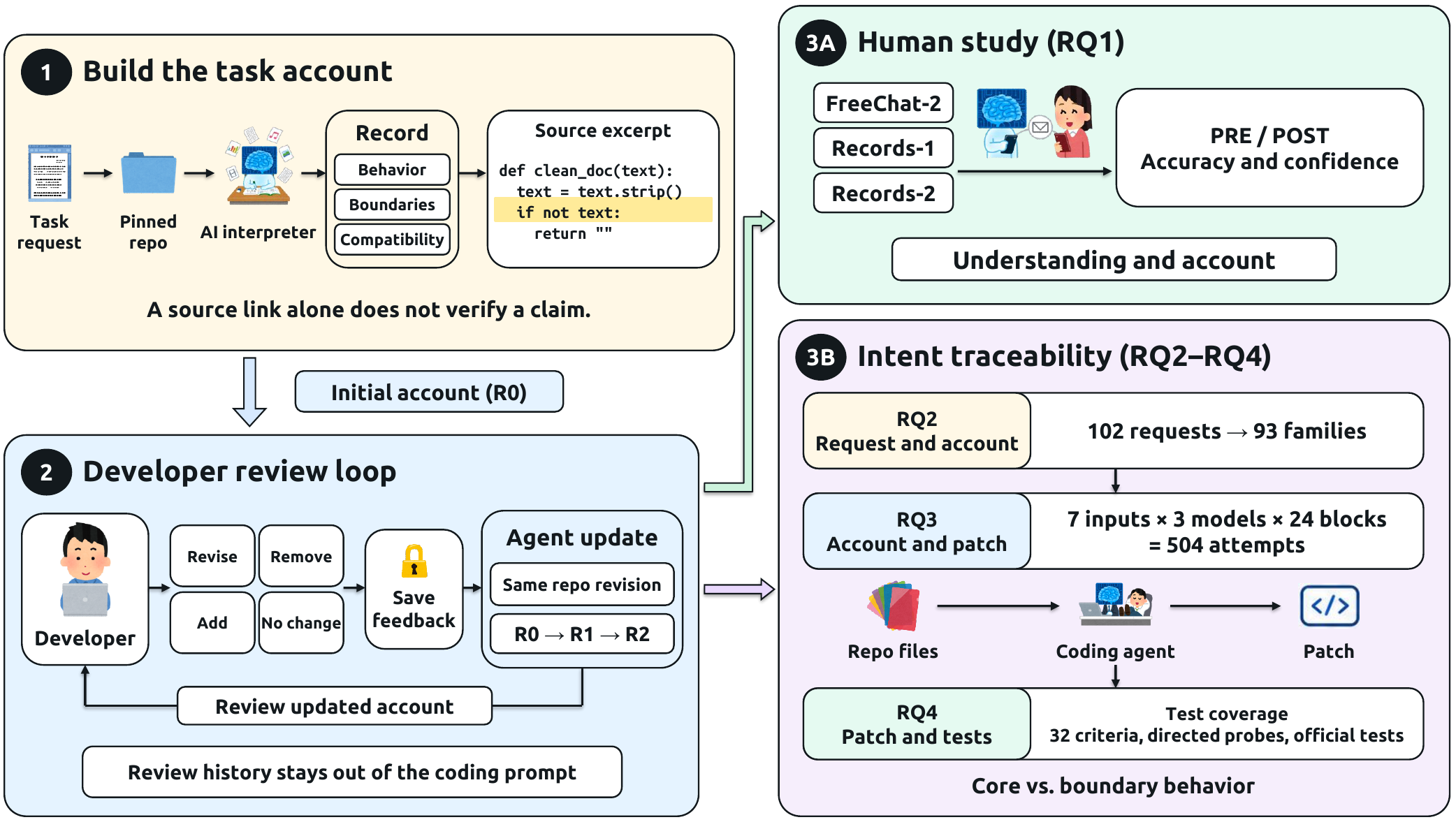}
\caption{Source-linked review and the two parts of the study. The loop shows Records-2. The code excerpt is schematic.}
\Description{On the left, interpretation creates source-linked Records and an iterative review loop updates the task account. On the right, one branch shows the human study and parallel pre- and post-assessments. The other follows requests through revised accounts and patches and compares the requested calls with task criteria.}
\label{fig:ceti_pipeline}

\end{figure}

Participants reviewed the task account in one of three workflows (Table~\ref{tab:human_conditions}). In the two source-linked workflows, the review interface presents the account as a set of Records. Each Record pairs a proposed constraint with a source passage that a developer can inspect in context~\citep{ko2006information,kersten2006taskcontext,hayes2006tracing}. A task constraint specifies a requirement for the change, such as the default value of a new option. In FreeChat-2, the account is prose and developers give free-text notes. R0 and F0 denote the initial Records and FreeChat accounts, and R1/R2 and F1/F2 the accounts after one or two review--update cycles. Figure~\ref{fig:ceti_pipeline} shows how the same review supplies material for the human and coding parts of the study.

\begin{table}[tbp]
\centering
\caption{Review workflows. All participants complete PRE before the three case interactions and POST after them. Each workflow has eight participants.}
\label{tab:human_conditions}
\begin{tabularx}{\textwidth}{@{}l>{\raggedright\arraybackslash}p{0.27\textwidth}Y@{}}
\toprule
\displayheader
\textbf{Workflow} & \textbf{Review input} & \textbf{Account sequence} \\
\midrule
\condFreeChat & Free-text review note or no changes & F0 $\rightarrow$ Review 1/update $\rightarrow$ F1 $\rightarrow$ Review 2/update $\rightarrow$ F2 $\rightarrow$ final read \\
\addlinespace[2pt]
\condRecordsOne & Sparse statement-level actions & R0 $\rightarrow$ Review 1/update $\rightarrow$ R1 $\rightarrow$ final read \\
\addlinespace[2pt]
\condRecordsTwo & Sparse statement-level actions & R0 $\rightarrow$ Review 1/update $\rightarrow$ R1 $\rightarrow$ Review 2/update $\rightarrow$ R2 $\rightarrow$ final read \\
\bottomrule
\end{tabularx}
\end{table}

The interpretation model, which generates the account, receives the task and repository context from a fixed revision. It proposes constraints on requested behavior, boundary cases, and compatibility with existing code. We ask the model to propose five to eight distinct constraints and to omit navigation advice and generic testing suggestions. Before displaying a Record, the review interface resolves the cited file and line range at that revision and normalizes whitespace in the excerpt. Developers can then assess how far the passage supports the statement.

Developers can revise or remove a Record, add a statement, or indicate that they have no further changes or cannot assess the account confidently. Untouched statements retain their status as model-authored proposals, and the review history distinguishes model-authored claims from the developer's revisions~\citep{clark1989contributing,clark1991grounding}. The account stays fixed during each review so that each request refers to a known version~\citep{schmidt1996coordination}. The model then updates the account from that version and the saved feedback, and the developer reads the selected account after the final update. We save the account shown at each round and at the final reading. The coding agent receives the selected account but no review history. The running example below follows one Record through this cycle: a neighboring option illustrates the type of setting, and the developer supplies the desired default for the new option.

\begin{runningexample}{Running example: a default in Haystack's DocumentCleaner}
\small
\textbf{R1 Record \texttt{ascii-only-config}.}
“DocumentCleaner must expose an ascii\_only mode that converts accented letters to their regular ASCII equivalents and removes remaining non-ASCII characters, without introducing an external unidecode dependency.”

\smallskip
\textbf{Cited source.} \url{haystack/components/preprocessors/document_cleaner.py:29--53}.
Constructor excerpt with an existing boolean option: \texttt{remove\_empty\_lines: bool = True}.

\smallskip
\textbf{Developer Revise.} “Clarify that ascii\_only should be a boolean defaulting to False.”

\smallskip
\textbf{R2 statement.} “DocumentCleaner must expose an ascii\_only boolean mode that converts accented letters to ASCII equivalents and removes all remaining non-ASCII characters without adding an external unidecode dependency.”

\smallskip
\textbf{Coding input.} R2 states the boolean type and omits the proposed default.
\end{runningexample}

\subsection{Cases and Task Materials}
\label{subsec:tasks_instrument}

The study uses ten feature-implementation cases from FEA-Bench at fixed repository revisions~\citep{feabench2025}. Table~\ref{tab:cases} summarizes the requested changes. Each package retains the original benchmark task, pinned revision, eight starting-file paths, and a reviewed ledger of task constraints. The ledger connects each constraint to supporting task text or repository evidence. Reference patches, benchmark-added tests, and test selectors are kept for offline evaluation.

\begin{table}[tbp]
\centering
\caption{The ten study cases. Identifiers are the repository and case suffix from the FEA-Bench instance ID.}
\label{tab:cases}
\begin{tabularx}{\textwidth}{@{}lcY@{}}
\toprule
\displayheader
\textbf{Repository} & \textbf{Case} & \textbf{Requested change} \\
\midrule
Astropy & 13499 & Expose configuration-item details through \texttt{ConfigNamespace.help()}. \\
\addlinespace[2pt]
Astropy & 16677 & Add cached properties indicating fixed, tied, or bounded model parameters. \\
\addlinespace[2pt]
Boto3 & 11 & Compare resources by identifiers and refresh cached attributes after actions. \\
\addlinespace[2pt]
Conan & 11678 & Make calculated Autotools flags available before environment construction. \\
\addlinespace[2pt]
Conan & 17518 & Select the profile context shown by the command-line interface. \\
\addlinespace[2pt]
Haystack & 7009 & Decode \texttt{ByteStream} data to text with a selected encoding. \\
\addlinespace[2pt]
Haystack & 8103 & Add Unicode normalization and ASCII-only document cleaning. \\
\addlinespace[2pt]
Kafka-Python & 1955 & Provide consistent value-based equality and hashing for ACL objects. \\
\addlinespace[2pt]
Falcon & 1603 & Select the most specific registered exception handler. \\
\addlinespace[2pt]
TileDB-Py & 2041 & Improve diagnostics for invalid query-condition expressions. \\
\bottomrule
\end{tabularx}
\end{table}

During the study, we removed administrative details about issues and pull requests from the task descriptions; the requirements, repository revisions, reference patches, tests, and assessment items stayed the same. Participants use a shared read-only repository viewer with the eight starting files as navigation shortcuts and access to other permitted files. The interpretation and coding inputs exclude assessment questions, answer keys, and participant responses.

\subsection{Participants and Allocation}
\label{subsec:participants_design}

Of 34 participant accounts, 24 represented distinct participants who completed the protocol. We excluded six superseded attempts, three withdrawals, and one duplicate account. Eligibility depended on administrative status and protocol completion, regardless of scores or timing.

Before allocation, participants report their experience with programming, Python, code review, existing codebases, and AI coding tools~\citep{siegmund2014experience,demello2021experience}. Self-reported programming experience was less than one year for three participants, one to three years for nine, three to five years for seven, and more than five years for five. Python ability was reported as 1--2 by 11, 3 by eight, and 4--5 by five participants on a five-point scale. Seven reported reviewing code at least weekly, and 18 reported having modified, submitted changes to, or maintained an existing codebase. Twelve reported using AI coding tools on at least four days per week.

Each participant receives FreeChat-2, Records-1, or Records-2 for all three cases. We formed triplets by matching each later participant to an anchor participant on the background profiles collected before assignment, and a deterministic rule assigned one member of each triplet to each workflow; replacements inherited the original assignment slot. Each workflow had eight completions, two for each of the four ordered schedules of three cases.

\subsection{Instrument and Procedure}
\label{subsec:instrument}

The instrument contains 30 parallel A/B item pairs, three per case. Each item has four answer options. \emph{Comprehension} tests an explicit task constraint. \emph{Application} asks which implementation decision satisfies the relevant constraints. \emph{Integration} uses both task text and repository evidence. The labels define the content blueprint and are hidden from participants. The construction follows evidence-centered assessment and multiple-choice item-writing principles~\citep{mislevy2003assessmentstructure,messick1995validity,haladyna2002itemwriting}.

Form A retains the 30 previously reviewed items. Form B uses a distinct scenario for each corresponding constraint and cognitive level. Two independent reviewers assessed Form B and the A/B pair relations, with disagreements adjudicated before use. A cognitive pilot across the three workflows informed the instrument and procedure.

PRE and POST are open-book with the same task and repository access. Participants see one form in PRE and the other in POST, according to their allocation slot. Each response contains an answer and confidence from 0 to 100. No correctness feedback is given.

\label{subsec:procedure}
The consent materials described voluntary adult participation, the right to stop without giving a reason, what data were collected, and restrictions on external assistance. After consent, profile collection, and allocation, participants inspect the three tasks and repositories and answer nine PRE questions. They then complete the assigned review workflow for each case. After all three interactions, participants answer nine POST questions using the opposite parallel form. They then complete the same eight-item, five-point adapted Explanation Satisfaction Scale (ESS) separately for each final case account~\citep{hoffman2023ess}. Records participants subsequently rate usefulness, reasonableness, and actionability.

\subsection{Coding Experiment}
\label{subsec:coding_experiment}

The coding experiment uses the two workflows with two review rounds. Records-2 provides three successive accounts for each case (R0, R1, and R2), and FreeChat-2 provides the initial and final prose accounts (F0 and F2) at the same review depth. F0 and R0 are separate generated accounts, each paired with its own reviewed successor. The Records-1 group took part only in the human study. Each of the eight Records-2 participants contributed three cases. We paired each participant with a FreeChat-2 participant on the same task schedule, matching by sorted participant identifiers within schedules. Each pair contributed three source blocks, one per case. For each of the 24 blocks, each model received seven inputs in separate copies of the same repository revision (Table~\ref{tab:coding_conditions}). Each model thus made 168 attempts, 504 in total across Luna, Sol, and Astra.

\begin{table}[tbp]
\centering
\caption{Coding inputs in each of the 24 source blocks. FullTask receives the complete participant-visible task description; the remaining conditions share a minimal task anchor. Every condition receives the same pinned repository.}
\label{tab:coding_conditions}
\begin{tabularx}{\textwidth}{@{}lY@{}}
\toprule
\displayheader
\textbf{Condition} & \textbf{Task and account input} \\
\midrule
\condControl & Minimal task anchor, with no account. \\
\addlinespace[2pt]
FullTask & Complete participant-visible task description, with no generated account. \\
\addlinespace[2pt]
FreeChat-0 & The paired FreeChat trajectory's initial F0 prose, as first displayed before review. \\
\addlinespace[2pt]
\condFreeChat & The paired FreeChat participant's final F2 prose. \\
\addlinespace[2pt]
Records-0 & Initial R0 statements and evidence, as first displayed before review in the matched Records-2 trajectory. \\
\addlinespace[2pt]
\condRecordsOne & R1 statements and evidence from the matched Records-2 trajectory. \\
\addlinespace[2pt]
\condRecordsTwo & Final R2 statements and evidence from the same trajectory. \\
\bottomrule
\end{tabularx}
\end{table}

FullTask uses the complete task description shown to participants, including its task-visible constraints. The same FullTask input is executed independently in every source block for that task, so these repetitions capture variation across attempts on the same task input.

All inputs except FullTask include a minimal task anchor identifying the change area. The same coding instructions direct agents to inspect relevant repository files, map requirements to edits and checks, and implement and repair within one 180-second attempt. We scored adherence with 32 executable task criteria, behavioral checks that we derived from task-visible requirements and validated separately. We also ran the official FEA-Bench feature and regression suites and report them as separate measures. The task criteria provide the reference for measuring request coverage. The additional probes ask what happens on particular invocations and do not enter the adherence score.

\textit{Runtime and provenance}.\label{subsec:runtime} Human-study interpretation used read-only GPT-6 Astra with medium reasoning. Coding used GPT-6 Luna, Sol, and Astra at low reasoning through native Codex CLI 0.157.1, with isolated writable workspaces and offline repository tools. Anchor-only, FreeChat-2, Records-1, and Records-2 ran in one batch, and FullTask, FreeChat-0, and Records-0 in a later batch. We retained all attempts, including failures and empty patches. The interpretation model accesses a pinned repository snapshot through bounded context retrieval or read-only repository inspection.

\subsection{Measures and Analysis}
\label{subsec:measures_analysis}

\subsubsection{Understanding (RQ1)}
\label{subsec:rq1}

We treat the comparison of workflows as exploratory. The primary RQ1 analysis uses one observation per participant, with 24 participants across three groups of eight. Each participant's PRE and POST accuracies are each computed from nine items. Let $Y_{i,\mathrm{pre}}$ and $Y_{i,\mathrm{post}}$ denote participant $i$'s two accuracies. With FreeChat-2 as the reference workflow and Schedule~1 as the reference schedule, the primary model is
\begin{equation}
\begin{split}
Y_{i,\mathrm{post}} ={}& \beta_0 + \beta_{\mathrm{pre}}Y_{i,\mathrm{pre}}
 + \beta_1\mathbf{1}(C_i=\text{Records-1}) \\
 &+ \beta_2\mathbf{1}(C_i=\text{Records-2})
 + \sum_{s=2}^{4}\gamma_s\mathbf{1}(S_i=s) + \varepsilon_i.
\end{split}
\label{eq:human_contrast}
\end{equation}
The primary contrast is Records-2 minus FreeChat-2, estimated by $\hat\beta_2$. We report the adjusted percentage-point difference, an HC3 95\% confidence interval, a two-sided $t$-based $p$ value, and the raw participant PRE/POST distributions. Records-2 minus Records-1 ($\beta_2-\beta_1$) and Records-1 minus FreeChat-2 ($\beta_1$) are secondary contrasts, with Holm adjustment across these two tests. The latter varies both format and review depth.

Secondary outcomes are PRE--POST accuracy gain, Brier score, and adapted ESS. For correctness $y_j\in\{0,1\}$ and confidence probability $p_j$, the Brier score is the mean of $(p_j-y_j)^2$~\citep{brier1950}. The adapted ESS score is the mean of its eight five-point responses, and case scores are averaged within participants. To relate answers to the final account, we cross-classify each Records-2 participant's PRE and POST answers on a constraint with that constraint's coverage in the final R2 account.

Sensitivity analyses adjust for the source of the collected records, use schedule-stratified permutation, omit one participant or one schedule at a time, and examine the original preassignments.

\subsubsection{Requests and Account Revision (RQ2)}
\label{subsec:rq2}

\textit{Process analysis}. Two researchers independently inspected all 120 review packages across 72 participant--case trajectories and reconciled their source classifications. Two reviewers independently verified the LLM-assisted segmentation and evidence locations. A request occurrence is a segment of a note or operation. For removals, the segment is linked to the statement targeted for removal. The segmentation retains repeated requests and records uncertainty in its own category. For expression and fulfillment, the unit is the whole note or operation.

\textit{Final-account assessment}. After freezing the accounts, we used a rubric to assess each of the 24 R2 accounts against the three constraints for its case. Full coverage requires the substantive requirement and its conditions, which may be expressed across several Records. Two reviewers independently confirmed all 72 coverage labels and the constraint set. To assess statement quality, we sampled up to five Records per account without replacement, for a total of 120 of 163 Records. Two independent LLM pre-reviews were followed by expert cross-checking and confirmation of a consolidated matrix for correctness, evidence support, redundancy, and misleading risk.

\textit{Review effort and cost}.\label{subsec:effort} We sum foreground-visible review time within each participant across assigned rounds as a measure of the time spent making requirements explicit~\citep{schmidt1992articulation}. We excluded one Records-2 round that had been left running in the background (10,458.7 seconds), and with it that participant's three-case total, from the timing summaries.

We estimate coding and interpretation costs at the attempt level using reference API prices, including failed attempts with observed usage, and estimate the second-round increment by comparing R1 and R2 within each source case.

\subsubsection{Implementation (RQ3)}
\label{subsec:rq3}

\textit{Task-level scores}. The coding comparison measures task-constraint adherence, audited-scope success, and the fractions of official feature and regression tests passed. Audited-scope success requires every applicable task criterion and official regression check to pass. For each of the 504 attempts, the analysis links the coding input to its patch and criterion results. The seven conditions retain the same source blocks within each task. Summaries first average source blocks within each task and then weight the ten tasks equally. The 24 blocks derive from eight ordered source pairs and 16 distinct source participants, and the same blocks are reused across models.

The task-level contrasts are R2$-$R0 and F2$-$F0, which describe the change from an initial account to its reviewed and updated successor. Comparisons with FullTask locate account-based generation relative to direct generation from the complete task. R1$-$R0 and R2$-$R1 decompose the Records trajectory descriptively. We report directions of change by task and block.

\textit{Linking answers to criteria}. The analyses in the rest of this subsection were defined after we observed the coding outcomes. We link each parallel PRE/POST item pair to its task constraint and that constraint to criterion outcomes from the same source block. An analyst used LLM assistance to map 30 task constraints to 32 executable task criteria. Each link contributes a paired pass/fail comparison within a model. We also report the one-to-one links to show the comparison without shared criteria. For FreeChat-2, the analysis links responses to criterion outcomes; we assessed final constraint coverage only for Records-2.

\textit{Request families and linked runs}.
We grouped repeated requests from the same participant and case into a request family. Grouping nine repetitions with their earlier occurrences turned the 102 request occurrences from RQ2 (79 from Records-2, 12 from FreeChat-2, and 11 from Records-1) into 93 families. Thirty-five families concerned evidence, presentation, process, or clarification. The remaining 58 concerned core or boundary behavior, implementation choices, deliverables, or conflicting proposals. For each behavioral family with coding runs, we linked the request to the account, patch, and check for each run. This linked 48 families to 192 distinct coding runs. Because a run could cover several families, there were 417 links across R0, R1, R2, F0, and F2. The ten unlinked behavioral families came from the Records-1 group, whose accounts did not enter the coding comparison; they include two conflicting proposals and one boundary request that conflicts with the official tests. Excluding two Records-2 boundary requests that conflict with the official tests and two FreeChat-2 families with conflicting proposals left 41 Records-2 families and three FreeChat-2 families, which we call compatible.

Text search identified candidate passages for semantic assessment. Two researchers completed separate forms with LLM assistance and then discussed their assessments. The forms recorded request type, expression in each account, test coverage, and implementation.

\textit{Implementation and test evidence}.
Each link between a request family and a coding run counts as one implementation unit. Of 417 links, 387 had executable or static evidence. We used an exactly matching task criterion for 180 links, a focused probe for 168, and source or file inspection for 39. Each probe ran a reconstructed version of the patched method with controlled dependencies. The remaining 30 links were unresolved.

\textit{Request timing and declining comparisons}.
For each compatible Records-2 family and model, we compared all three patch outcomes with the round in which the developer first made the request. We counted changes between endpoints and reversals at the intermediate stage. We then read the corresponding account versions for every family with a change at either step, alongside stable examples. To find where review was followed by a worse patch, we also compared F2 with F0 and R2 with each of R0, FullTask, and Anchor-only within each model and source block. Whenever adherence, official feature performance, or audited-scope success declined, we examined the accounts, patches, and test results.

\subsubsection{Test Coverage (RQ4)}
\label{subsec:testcoverage}
We compared requests from all three groups with the 32 task criteria. A request can be compared with an assertion even when no patch was generated from the account. Core requests specify the principal behavior of the change. Boundary requests specify when or how it must hold, such as after a repeated call or with a particular operand order. For example, selecting a profile is a core behavior and limiting JSON output to that selection is a boundary condition. A criterion matches exactly when it exercises the requested behavior under the stated conditions. A partial match covers only part of the request. We distinguished missing checks from assertions that require an incompatible result.

For selected calls with linked patches, we paired the task criterion with a focused probe on the same patch. When the criterion passed and the probe failed, we compared the inputs and expected outputs of the two checks.
\section{Results}
\label{subsec:results}
We compare participants' answers before and after review and relate them to the final account (RQ1), and we examine the revisions they requested (RQ2), together with the time the review took. We trace both to the generated patches (RQ3) and examine which requested behaviors the task criteria exercise (RQ4).

\subsection{Results on RQ1: Understanding}
\label{subsec:rq1_results}
\begin{figure}[t]
\centering
\includegraphics[width=\linewidth]{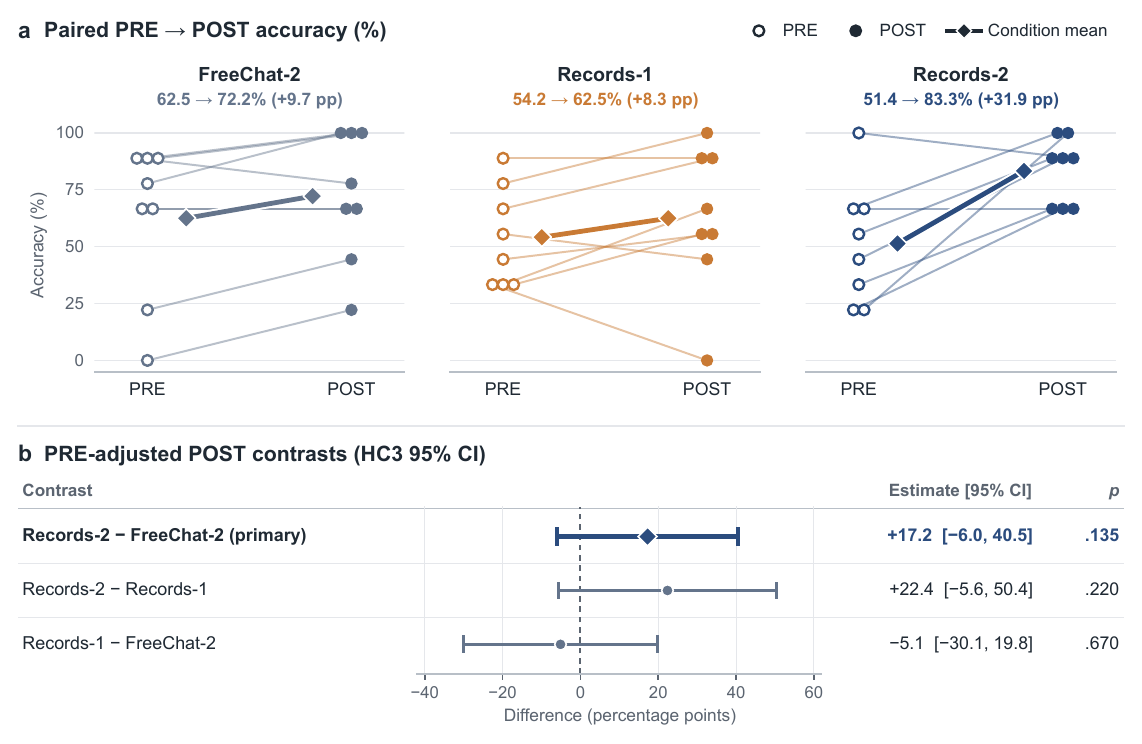}
\caption{Participant-level understanding: (a) PRE and POST accuracy; (b) adjusted POST contrasts with 95\% confidence intervals.}
\Description{The upper panel shows eight paired PRE and POST accuracies in each of three workflows, with open PRE markers, filled POST markers, and direct condition means. The lower panel shows adjusted differences with 95 percent intervals: 17.2, 22.4, and minus 5.1 percentage points; every interval includes zero.}
\label{fig:rq2distributions}
\end{figure}

Mean accuracy rose in all three groups, most in Records-2. Across eight participants per workflow ($N=24$), mean accuracy rose from 62.5\% at PRE to 72.2\% at POST in FreeChat-2 ($+9.7$ percentage points), from 54.2\% to 62.5\% in Records-1 ($+8.3$), and from 51.4\% to 83.3\% in Records-2 ($+31.9$; Fig.~\ref{fig:rq2distributions}a). Because Records-2 also started lowest, the primary contrast adjusts for PRE accuracy and schedule. The adjusted Records-2 minus FreeChat-2 contrast was $17.2$ percentage points (HC3 95\% CI $[-6.0,40.5]$, two-sided $t$-based $p=.135$, residual df $=17$; Fig.~\ref{fig:rq2distributions}b). Sensitivity analyses gave estimates between 11.1 and 23.6 percentage points, and all corresponding HC3 intervals included zero.

\begin{figure}[tbp]
\centering
\includegraphics[width=\linewidth]{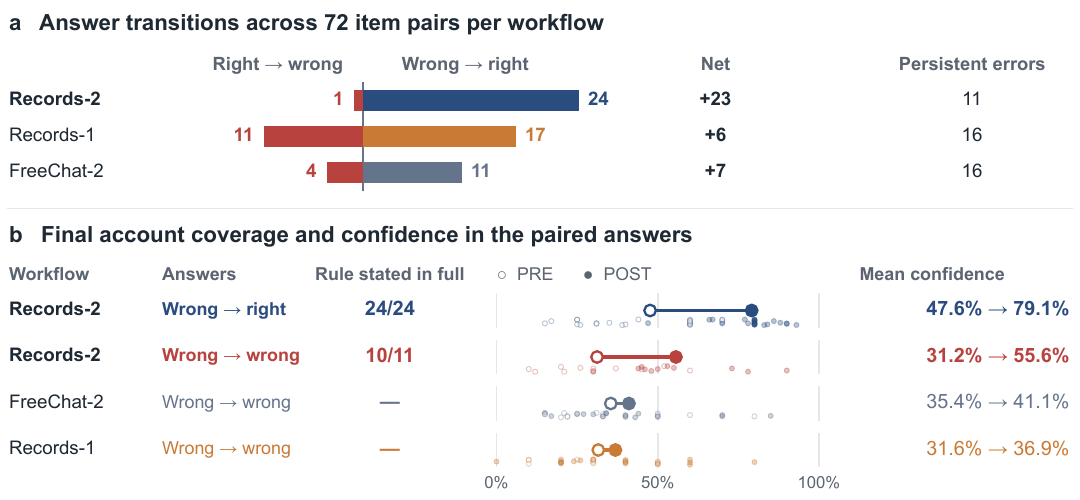}
\caption{Answer transitions and confidence. Each workflow contributed 72 item pairs from eight participants. In (b), large circles show means and faint circles show individual ratings. The fractions show how often the final account stated the rule in full. We assessed coverage only for Records-2.}
\Description{The final account stated the rule in full for all 24 corrections and ten of the 11 persistent errors. Mean confidence rose in both groups of item pairs.}
\label{fig:rq1transitions}

\end{figure}

\textit{Answer transitions}. Records-2 gained 23 correct answers on net across the parallel forms, from 24 corrections and one reversal (Fig.~\ref{fig:rq1transitions}a). FreeChat-2 and Records-1 gained seven and six, with four and eleven reversals. In Records-2, correct answers increased at all three cognitive levels: comprehension rose from 17 to 23, application from 11 to 19, and integration from 9 to 18 out of 24 responses per level.

\textit{Answers and the final account}. Final Records-2 accounts stated the relevant constraint in full almost as often for persistent errors as for corrections (Table~\ref{tab:constructchain}). They fully covered all 24 item pairs that participants answered correctly only after review and 10 of the 11 pairs that participants answered incorrectly twice. Participants read the final account before POST. In these ten pairs, a developer therefore misapplied a rule that the account they had just read stated in full.

\begin{table}[tbp]
\centering
\caption{Coverage of the rule in the final Records-2 account by answer transition. Each pair links one participant's PRE and POST answers for the same constraint.}
\label{tab:constructchain}
\begin{tabularx}{\linewidth}{@{}Yccc@{}}
\toprule
\textbf{PRE to POST} & \textbf{Item pairs} & \textbf{Fully stated} & \textbf{Partly stated}\\\midrule
Wrong to right & 24 & \textbf{24/24} & 0\\
Wrong to wrong & 11 & \textbf{10/11} & 1\\
Right to right & 36 & 35/36 & 1\\
Right to wrong & 1 & 1/1 & 0\\\midrule
\textbf{Total} & \textbf{72} & \textbf{70/72} & \textbf{2}\\\bottomrule
\end{tabularx}
\end{table}

\textit{Confidence and self-assessment}. Records-2 showed the largest reduction in mean Brier score, from $0.185$ to $0.102$. Scores also fell in FreeChat-2 ($0.150$ to $0.115$) and Records-1 ($0.300$ to $0.273$). Mean confidence rose by $+9.4$, $+7.9$, and $+21.6$ percentage points in FreeChat-2, Records-1, and Records-2, respectively. On the 11 item pairs that Records-2 participants answered incorrectly twice, mean confidence nonetheless increased from 31.2\% to 55.6\% (Fig.~\ref{fig:rq1transitions}b). These pairs came from five participants across eight tasks. In a post hoc check, omitting each contributing participant in turn left a mean increase of 17.8 to 31.1 percentage points. Records-2 participants also rated their final accounts highest, with an adapted ESS mean of $4.54$ (SD $0.23$), compared with $3.36$ (SD $1.20$) for FreeChat-2 and $3.29$ (SD $0.62$) for Records-1. As a group, they rated their ability to assess the accuracy of the accounts at 4.29 out of 5 and their ability to judge when to rely on them at 4.21. High ratings of the accounts and of their own ability thus coexisted with rising confidence in answers that remained wrong.

\begin{rqanswerbox}
\textit{Answer to RQ1}. Two rounds of source-linked review produced the largest gain in understanding, but the adjusted difference from two rounds of prose review was imprecise ($+17.2$ percentage points, 95\% CI $[-6.0,40.5]$). Records-2 participants rated their accounts highest. Yet their confidence rose even on the 11 item pairs they answered incorrectly twice, and the final account stated ten of these rules in full. A complete account did not ensure that developers understood the rule it stated.
\end{rqanswerbox}

\subsection{Results on RQ2: Requests and Account Revision}
\label{subsec:rq2_results}
\textit{Review activity across workflows}. Participants submitted all 120 expected review packages across 72 participant--case trajectories, recording 32 nonempty notes and 42 Record operations (Table~\ref{tab:reviewcensus}). In Records-2, actions appeared in 16 first-review packages and five second-review packages. Seventeen second-review packages contained neither an action nor a note. The model still changed statement wording in 16 of these accounts.

\begin{table}[!hb]
\centering
\caption{Review activity and requests. Each round covers 24 packages per workflow. A single note or Record operation can contain several requests. Repeated requests count each time they appear.}
\setlength{\tabcolsep}{3pt}
\label{tab:reviewcensus}
\begin{tabularx}{\linewidth}{@{}Yccccc@{}}
\toprule
\textbf{Workflow} & \textbf{Round} & \makecell{\textbf{Unable to}\\\textbf{assess}} & \makecell{\textbf{Notes and}\\\textbf{operations}} & \makecell{\textbf{With a}\\\textbf{request}} & \makecell{\textbf{Request}\\\textbf{occurrences}}\\\midrule
FreeChat-2 & 1 & 12 & 8 & 7 & 8\\
 & 2 & 8 & 7 & 4 & 4\\\cetiGroupRule
Records-1 & 1 & 15 & 17 & 11 & 11\\\cetiGroupRule
Records-2 & 1 & 2 & 32 & 30 & 64\\
 & 2 & 1 & 10 & 10 & 15\\\midrule
\textbf{Total} & & \textbf{38} & \textbf{74} & \textbf{62} & \textbf{102}\\\bottomrule
\end{tabularx}
\raggedright
\par\smallskip\noindent The third column counts packages in which the participant could not confidently assess at least one item.
\end{table}

The two Records groups differed in the first round, when both used the same interface, cases, and R0 review procedure. Six of eight Records-1 participants reported that they could not confidently assess some items in 15 of 24 packages. Only one of eight Records-2 participants gave this response, in two of 24 packages. The groups made 11 and 64 requests, respectively (Table~\ref{tab:reviewcensus}).

\begin{figure}[tbp]
\centering
\includegraphics[width=\linewidth]{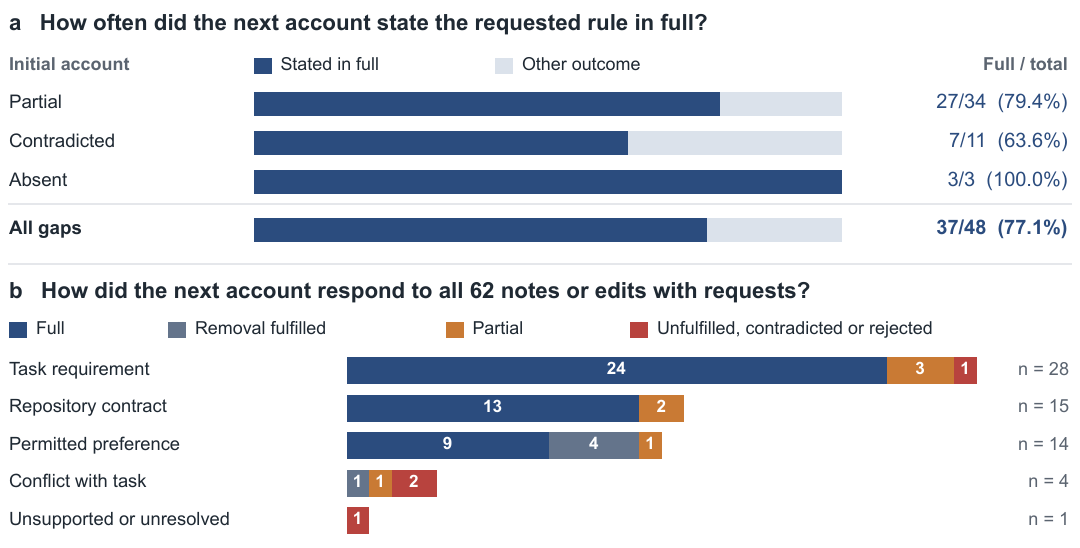}
\caption{Changes in the next account. Panel (a) excludes five removals and nine rules already stated in full. Panel (b) groups all 62 notes or edits by how the request related to the task. The next account fulfilled 51, including five removals. Of the 43 backed by the task or repository, 37 were expressed in full.}
\Description{Of 48 notes or edits addressing a gap or contradiction, 37 were followed by a fully stated rule in the next account. Four of the 62 notes or edits conflicted with the task.}
\label{fig:rq2refinement}
\end{figure}

\textit{Requests and the next account}. Review notes and operations contained 102 request occurrences and one uncertainty segment. Requests appeared in 62 of 74 notes or operations, and 17 of those units contained multiple requests. The next account fulfilled the changes requested in 51 of the 62 notes or operations, including all five removals. Of the 57 notes or operations requesting changes other than removal, nine concerned a constraint that the account already stated in full. The remaining 48 concerned constraints that the account stated partially (34), contradicted (11), or omitted (three). In 37 of these 48 cases, the next account stated the requested constraint in full (Fig.~\ref{fig:rq2refinement}a). A revision could also address only part of a request, as in the running example.

\textit{How requests related to the task}. Task requirements supported 28 of the 62 notes or operations, and repository contracts supported 15. Fourteen expressed permitted preferences, four conflicted with the task, and one was unsupported or unresolved (Fig.~\ref{fig:rq2refinement}b). Of the 43 supported notes or operations, the next account expressed 37 fully and five partially, and omitted one. Removing a required statement can fulfill a request while changing the task specification.

\textit{Final-account coverage and evidence support}. The 24 final R2 accounts contained 163 Records and fully expressed 70 of 72 task constraints, with two partially expressed. Full coverage averaged 97.2\% across participants, or 98.6\% when partial coverage received half credit. Table~\ref{tab:constructchain} breaks this coverage down by participants' answer patterns (RQ1). Coverage did not guarantee support, however: a citation could point to the correct lines yet offer little support for a claim. Across 120 Records accounts, all 1,040 excerpts matched the cited lines after whitespace normalization. Yet the cited passages failed to support nine of the 120 statements sampled from final R2 accounts. Review could repair such a citation. In Astropy, a statement about a configuration name initially cited lines 183--207, and the update cited lines 84--89, which contain the decisive assignment at line 88.

\textit{Review effort}.\label{subsec:resource_results} Median foreground-visible review time over three cases ranged from 5.3 to 7.9 minutes across the workflows. Within matched Records-2 cases, the second review added a median of 46.0 seconds across 23 timing pairs. Median increases in the estimated cost of the full workflow ranged from \$4.47 to \$4.48 across models, each based on 17 complete pairs.

\begin{rqanswerbox}
\textit{Answer to RQ2}. Developers mostly asked to complete or correct constraints that the account stated partially or contradicted. The next account fulfilled most requests (51 of 62 notes or operations), and the final accounts stated nearly all task constraints in full. Four requests, however, conflicted with the task. A revision can follow the developer and still change the task, so whether an account followed a request and whether it preserved the task are separate questions.
\end{rqanswerbox}

\subsection{Results on RQ3: Implementation}
\label{subsec:intentcarryover}

\textit{How review changed task scores}. Review changed task scores little, and the direction depended on the model and the measure. Across the ten equally weighted tasks, R2 adherence increased over R0 by $5.83$ percentage points for Luna and $4.17$ for Sol. It decreased by $0.83$ for Astra. F2 adherence differed from F0 by $-0.42$, $-4.17$, and $-5.83$ points in Luna, Sol, and Astra, respectively. Sol's adherence increased from R0 to R2 while audited-scope success and official feature performance declined. Astra passed all applicable criteria with FullTask and scored lower with R2, illustrating the limited headroom at high adherence. The mean for Luna was particularly sensitive to Conan 17518, which contributed five of the $5.83$ points in the R2 gain. The rest of this subsection traces these scores to individual answers and requests.

\textit{Linked criteria for corrected answers}. Corrected answers left the linked criterion outcomes almost unchanged, because most linked checks already passed with the initial account. The 24 Records-2 corrections came from six participants, spanned all ten tasks, and mapped to 32 pairs of criterion checks per model. With the final account, Luna went from 27 passes to 28, Sol from 29 to 29, and Astra from 31 to 31. Restricting the comparison to the 17 one-to-one links, each model gained some passes and lost others, with no net change. FreeChat-2 contributed 11 incorrect-to-correct transitions. On the corresponding 15 links, F0-to-F2 passes fell from 14 to 13 for Luna, remained at 14 for Sol, and fell from 15 to 14 for Astra.

\begin{figure}[!hb]
\centering
\includegraphics[width=\linewidth]{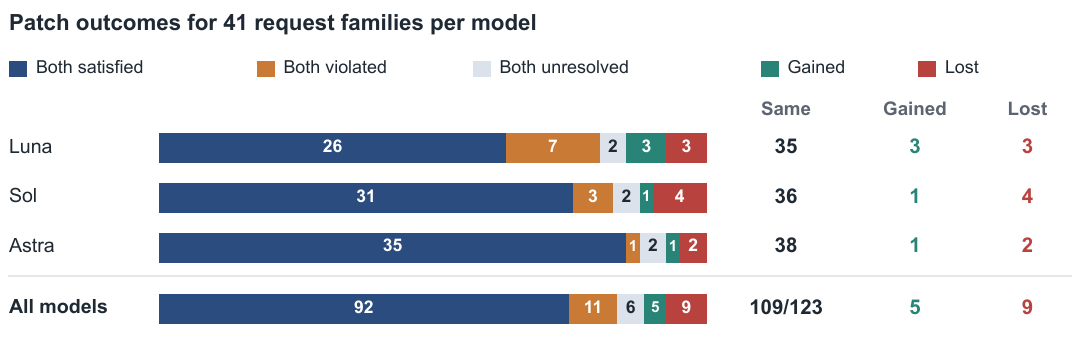}
\caption{Outcomes for the same request in patches generated from the initial (R0) and final (R2) accounts. A gain means the check changed from fail to pass. A loss means the reverse. Five of the 109 unchanged outcomes reversed at R1 before returning to the initial result. Two of the 14 changes preceded the request. Three shared check failures account for six of the nine losses.}
\Description{Across 123 comparisons, 92 requests were satisfied at both endpoints, 11 were violated at both and six remained unresolved at both. Five comparisons gained a pass and nine lost one.}
\label{fig:intentcarryover}
\end{figure}

\textit{When a requested behavior appears in the patch}. This analysis covers the 41 compatible Records-2 request families linked to coding runs (Fig.~\ref{fig:intentcarryover}). Most requested behaviors were already present before review and stayed present. Luna satisfied 29 of the 41 families before review and 29 after review. Only 26 passed at both stages; three gained a pass and three lost one. Sol gained one and lost four, and Astra gained one and lost two.

Comparing the 41 families across three models gave 123 comparisons involving 54 distinct final runs. The initial and final patches received the same label in 109 comparisons (92 satisfied, 11 violated, and six unresolved). In five of these, the intermediate patch reversed the verdict before the final patch restored it. Of the 14 comparisons with different endpoints, 13 already had their final verdict at R1. Developers first raised 35 of the 41 families in the first round, so a change at R1 usually followed the request. Two changes, however, preceded it. In TileDB, Sol began accepting the required operand combinations and Luna lost the check for a nonconstant value before the developer raised these points in round two. The 14 changes comprised five gains and nine losses across four tasks. Omitting Conan 11678 left three gains and three losses. On two trajectories in that task, a single criterion checked both the names of the flag lists and the export of their contents. Three pass-to-fail transitions on this criterion accounted for six of the nine losses. The joint failures leave open which property failed.

Patches also changed without a request. The 17 Records-2 second reviews that contained neither an action nor a note yielded 51 R1--R2 patch pairs, and in 16 of these reviews the model still reworded the account. Across these pairs, adherence rose in four and official regression performance fell in four. A change between stages can therefore reflect rewording by the model and variation between attempts as well as the request.

The order in which the accounts specified behaviors also need not match the order in which the behaviors appeared. In Conan 11678, R0 already prohibited duplicate flags on repeated calls, and R1 first specified that flags added after reading the calculated attributes must reach the next environment. Luna first passed both probes at R1 and continued to pass at R2.

\begin{figure}[tbp]
\centering
\includegraphics[width=\linewidth]{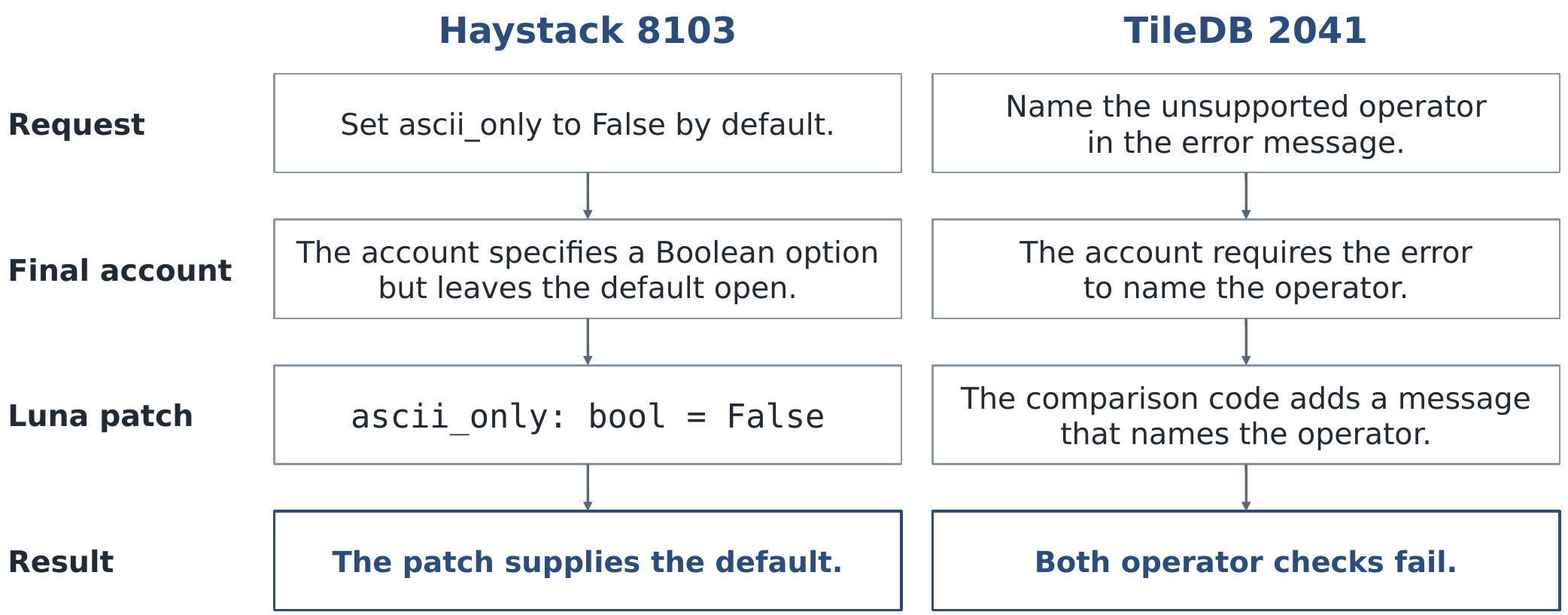}
\caption{Two of Luna's patches. In Haystack the patch supplied a default that the final account omitted. In TileDB the account required the operator name, but both checks failed when the parser visited operator nodes.}
\Description{Haystack sets \texttt{ascii\_only} to \texttt{False} by default. TileDB adds a message naming the unsupported operator in the comparison code, yet both operator checks fail.}
\label{fig:ceti_motivation}
\end{figure}

\textit{Where the patch departs from the account}. The patch could depart from the final account in either direction (Fig.~\ref{fig:ceti_motivation}). In the Haystack example, the developer asked for Python's built-in Unicode library and a default of \texttt{False}. The final account specified Unicode normalization and a Boolean option but left both details open. The Luna patch supplied both, as did the patches from the intermediate Records account and the final FreeChat account. In TileDB the discrepancy ran in the opposite direction. R2 explicitly required the error to name the unsupported operator. Luna's patch added such a message in the comparison code, but both checks failed when the parser visited operator nodes. Astra's patch for a TileDB R2 account with the same requirement changed the exception path and still failed the corresponding criterion.

\textit{Comparisons with lower scores}. A decline in adherence, official feature performance, or audited-scope success occurred in 31 matched comparisons involving 22 distinct post-review runs, 12 of them in Conan 11678. One source was a conflict between contracts. Conan's additional-flags criterion shifted from pass to fail in 15 comparisons involving 11 distinct post-review runs. In one Astra trajectory, the R0 account requested recipe additions in the calculated flag attributes, and the R2 account deferred those additions until environment generation. Each patch followed its account, and the R2 patch failed assertions that read the additions directly from the calculated attributes. Another source was the patch itself: like the TileDB error path described above, other declines traced to the patch rather than the account. In Falcon, Luna produced an empty F2 patch, losing three previously passing criteria. In Boto3, action-cache invalidation regressed in two comparisons, and a separate comparison lost audited-scope success while adherence and feature scores held. Both Conan 17518 declines were visible in the official feature suite with adherence unchanged.

\begin{rqanswerbox}
\textit{Answer to RQ3}. Review changed task scores little and rarely changed whether a patch satisfied a requested behavior. Initial and final patches agreed in 109 of 123 comparisons, and most requested behaviors were present before review. Of the 14 changes, two preceded the request, and five other comparisons reversed only in the intermediate patch. Patches also supplied details the account omitted and failed requirements it stated. The account therefore did not determine which requested behaviors the patch implemented.
\end{rqanswerbox}

\FloatBarrier
\subsection{Results on RQ4: Test Coverage}
\label{subsec:coverage_results}
\begin{figure}[tbp]
\centering
\includegraphics[width=\linewidth]{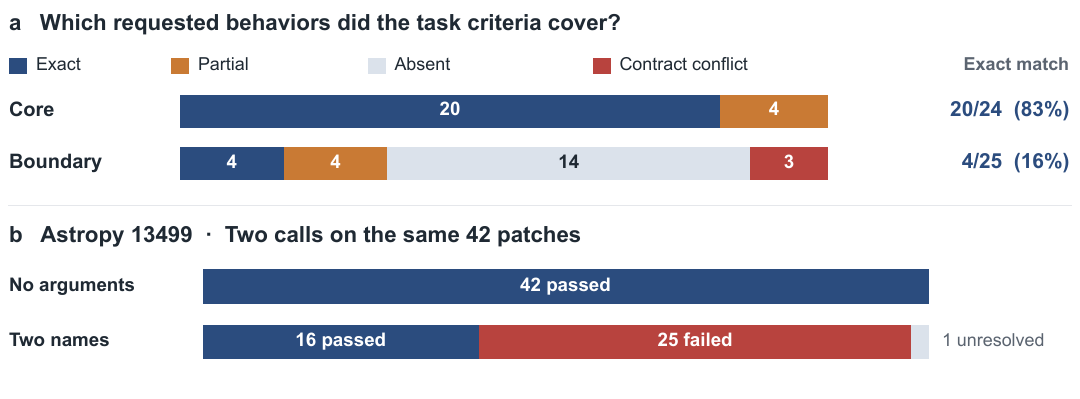}
\caption{Task criteria and requested calls. Panel (a) covers 49 core and boundary request families across all three workflows. The other five non-conflicting families concerned implementation choices or deliverables. Panel (b) compares two calls on each Astropy patch. The task criterion calls \texttt{help()} without arguments. The probe supplies two names.}
\Description{Task criteria exactly matched 20 of 24 core families and four of 25 boundary families. All 42 patches passed the no-argument check. With two names, 16 passed, 25 failed and one result was unresolved.}
\label{fig:testcoverage}
\end{figure}

Excluding four conflicting proposals left 54 behavioral families from the three groups, including families without linked patches. Of these, 49 concerned core behavior or boundary conditions. The other five concerned implementation choices or deliverables. Of 24 core families, 20 matched exactly and four matched partially. Of 25 boundary families, four matched exactly, four matched partially, 14 had no match, and three conflicted with the official test contract (Fig.~\ref{fig:testcoverage}a). Of seven tasks with both types of request, six had higher exact coverage for core behavior and one tied.

\textit{Requests outside the task criteria}. Some requested behaviors outside the task criteria failed for particular input forms. In TileDB, only nine of 42 patches accepted a constant on the left when wrapped in the documented \texttt{val()} syntax. By comparison, 41 preserved all six ordinary forms with a constant on the left, and 40 accepted a wrapped constant on the right. The combined variable--constant check requires both ordinary and wrapped forms and rejects invalid operand pairs. The task criteria do not directly check these combinations.

\textit{Two invocations on the same patch}.
A developer reviewing Astropy asked in both rounds to pass two names to a single help call. The initial account described one name or no arguments. Both updates said the evidence left multi-name support unspecified. All nine patches on this trajectory (three stages by three models) passed the task criterion, which calls help without arguments and checks that all entries appear. Every patch rejected two positional names.

Across all seven inputs for Astropy 13499, 25 of 42 patches exhibited this mismatch, including the nine above (Fig.~\ref{fig:testcoverage}b). The isolated call succeeded on 16 patches, and an output-file overload left one unresolved. The probe used a namespace with two items and checked that both names appeared, so it could detect an argument error but could not distinguish selection from listing every item.

Conan 17518 showed the same pattern for an output format. Six patches passed the host and build selection checks but failed to serialize the selected profile in JSON (Table~\ref{tab:pairedtestfailure}). Luna's R0 patch, for example, handled JSON output for a single selected profile, whereas with R2 the command returned an object that its formatter could not consume.

\begin{table}[tbp]
\centering
\caption{Patches that passed the existing criterion but failed the requested call. The last column restricts the comparison to patches from final accounts. Three of the seven Astropy mismatches in this subset came from the account whose reviewer requested the call.}
\setlength{\tabcolsep}{3pt}
\label{tab:pairedtestfailure}
\begin{tabularx}{\linewidth}{@{}lYYcc@{}}
\toprule
\textbf{Task} & \textbf{Existing check} & \textbf{Requested behavior} & \makecell{\textbf{All}\\\textbf{inputs}} & \makecell{\textbf{Final}\\\textbf{R2/F2}}\\\midrule
\makecell[tl]{Astropy\\13499} & List all entries with no arguments & Accept two names in one call & \textbf{25/42} & 7/12\\\addlinespace[4pt]
\makecell[tl]{Conan\\17518} & Check host and build selection & Serialize the selected profile as JSON & \textbf{6/42} & 2/12\\\bottomrule
\end{tabularx}
\end{table}
\FloatBarrier

Conan 11678 posed a different question, because the request itself conflicted with the official assertions. Across 84 patches, 27 met the developer's proposed separation rule, 55 violated it, and two remained unresolved.

\begin{rqanswerbox}
\textit{Answer to RQ4}. The task criteria exercised most core requests exactly (20 of 24 families) but few boundary requests (four of 25). On the same patches, a passing criterion could coexist with a failing requested call: in Astropy, 25 of 42 patches passed the no-argument check but rejected two names. A passing check shows that the patch handles the inputs the check uses, not the inputs the developer requested.
\end{rqanswerbox}

\FloatBarrier
\section{Discussion and Implications}
\label{subsec:discussion}

The results locate four links at which a developer's intent can change or be lost between review and testing. Each link calls for different evidence. The first two links concern the two debts during review, and the last two concern whether the intent that the account stated reached the patch and the tests. Sections~\ref{subsec:disc_understanding}--\ref{subsec:disc_tests} interpret the four links in the order of the chain and relate them to prior work. Section~\ref{subsec:implications} draws implications for practitioners, tool builders, and researchers.

\subsection{Understanding and Account: Cognitive Debt Remains}
\label{subsec:disc_understanding}
In our results, the two debts that \citet{storey2026intentdebt} distinguishes came apart. Review largely paid down intent debt, as the near-complete final accounts show, while cognitive debt remained, as the persistent errors on fully stated rules show. On Naur's view, a program's theory resides in the people who build it rather than in its documents~\citep{naur1985theory}, so a complete account cannot by itself pay down cognitive debt. \citet{qiao2026faster} found a separation between task performance and comprehension with Copilot; we observe a similar separation before implementation, between a complete specification and the developer's understanding. The rise in confidence on persistent errors makes cognitive debt harder to see, all the more because calibration improved overall. Approval with growing confidence gives no outward sign that a rule was misread. Because the persistent errors occurred within Records-2, this finding does not depend on the workflow comparison, which was too imprecise to attribute the gain in understanding to source-linked Records or to the second round alone.

\subsection{Request and Account: When Requests Change Contracts}
\label{subsec:disc_account}
Four requests conflicted with the task. In the clearest case, Conan 11678, the disagreement concerned \emph{when} a value should become available. Deferring flag composition until environment generation was consistent with the revised account. A caller reading the calculated attributes earlier would still encounter a change in behavior. Here the developer must decide whether the new timing is intentional and which callers rely on the old timing. Checking for the presence of the flags at the end of the process would leave that decision unresolved. This case shows that the latest intent version can itself conflict with an existing contract, so checking agents' actions against retained intent versions~\citep{palomba2026intent} would not reveal the conflict.

Such timing dependencies also limit what a citation shows: a citation can point to exactly the intended lines while omitting the caller that determines when a value is needed. Traceability research separates finding a plausible link from assessing its support~\citep{hayes2006tracing,sundaram2010traceability}. Reviewing a passage in the context of a specific use applies this distinction to Records and helps separate a citation that needs repair from a requirement that needs revision.

\subsection{Account and Patch: Departures in Both Directions}
\label{subsec:disc_patch}
The patch can depart from the account in both directions, supplying details the account omitted and failing requirements it stated. In Haystack, three different inputs led to patches with the same default, so the repository context shared across inputs may have supplied that detail rather than the reviewed wording. Comparing only the initial and final patches can also obscure when a behavior changed, because some changes preceded the request and some verdicts reversed only in the intermediate patch.

The direction of change can also depend on what is counted, because task adherence, official feature performance, and audited-scope success did not always move together. Evaluations of pre-coding interaction such as TiCoder and ClarifyGPT report how often the generated code passes benchmark tests~\citep{fakhoury2024ticoder,mu2024clarifygpt}. Our request-level traces show what such a score can leave out.

\subsection{Patch and Tests: Which Invocations the Tests Exercise}
\label{subsec:disc_tests}
Boundary requests were rarely matched exactly. They named particular invocations, orders, combinations, and states, and the criteria, derived from task-visible requirements, often left these conditions unchecked. A probe can exercise a single call in isolation, while a task criterion can require several properties to hold together.

The Astropy and TileDB cases show that neighboring invocations can take different paths, so a pass on one leaves the other untested. Whereas clarification benchmarks~\citep{li2023clarification,wu2025humanevalcomm} target gaps in the task description, our results suggest a complementary gap on the checking side: a requested invocation can be stated in the account and still be absent from the tests.

\subsection{Implications}
\label{subsec:implications}
\textit{Practitioners}. Approval and confidence are weak evidence that a rule was understood. Before approving an account, developers can write down the result they expect from a concrete call for a reviewed constraint and later compare it with what the code does. Running that call on the patch tests the requested behavior even when no existing assertion exercises it. When the request conflicts with an existing contract, as in Conan 11678, the expected result has to be settled first. The choice between another review round and such a check depends on how much later rework each avoids. In our study, a second Records review added a median of 46.0 seconds and changed few patch outcomes.

\textit{Tool builders}. A review tool can elicit a prediction for a concrete call on each reviewed constraint and later run that call on the patch, which connects the understanding and test links of the chain. When a request changes when a value becomes available, the tool can show the callers that read the value next to the cited passage. By comparing patches generated from successive accounts, the tool can show when a requested behavior first appeared.

\textit{Researchers}. Studies can measure cognitive debt in the developer separately from intent debt in the account, because nearly complete accounts coexisted with persistent misunderstanding. Evaluations can report request-level outcomes alongside task scores, because task scores in our study moved little while individual requested behaviors appeared, disappeared, or reappeared. Benchmarks can add checks for the boundary invocations that developers request and report shared criteria separately, so that a joint failure can be attributed to a property.
\section{Threats to Validity}
\label{subsec:threats_validity}

\textit{Construct validity}. We see seven threats to construct validity. First, parallel PRE/POST forms measure understanding within the session, and the adapted ESS measures perceived account quality rather than understanding. Second, notes and operations capture only what participants chose to express. Leaving a Record untouched can reflect uncertainty or a decision to focus elsewhere. Third, an analyst mapped 30 constraints to 32 criteria, allowing many-to-many links, and these links lack independent human validation. Fourth, foreground review time can include idle time and overlap repository viewing. Cost estimates use reference prices and the available usage data; actual charges were unavailable. Neither time nor cost covers rework after patch generation. Fifth, the 32 task criteria follow the participant-visible task and normative repository behavior. A boundary request that goes beyond both can lack an exact match by construction, so the exact-match rates describe these criteria rather than test suites in general. Sixth, we used the same assertions to classify requests and assess exact matches, so the exact-match rates depend on how we classified these requests. Seventh, we use intent debt and cognitive debt to name what the final account states and what the developer understands at the end of review. We do not observe the later cost that the debt metaphor implies, such as rework or maintenance effort.

\textit{Internal validity}. We see four threats to internal validity. First, group differences could affect both comparisons involving Records-2. Assignment was deterministic. After slot replacements, the groups differed in self-reported Python ability, code-review frequency, experience with existing codebases, and AI coding-tool use. Adjusting for PRE accuracy and schedule may leave differences in engagement or confidence. Records-1 participants reported confidence below 50\% on 21 of 39 correct PRE answers. The two Records groups already differed in request counts and reported ability to assess items before the second review. Second, recruitment and analysis decisions changed during the study. Recruitment briefly targeted 18 participants. After inspecting aggregate outcomes, we returned to a target of 24 balanced completions. The final stopping rule applied regardless of effect direction. The amended protocol also designated the primary model after data collection began and we had inspected aggregate outcomes. After replacements and exclusions, no original triplet remained complete for the planned within-triplet comparison. Third, the coding comparisons share inputs and batches. The R0, R1, and R2 comparisons follow the same Records-2 participants and cases. Each model generated one attempt per input and source block, and historical Luna repeats with fixed inputs show that adherence can vary between attempts. Model, batch date, and run order varied together, and the number of concurrent runs within a block differed across batches. We collected FullTask, F0, and R0 later than F2 and R2. Batch effects could therefore affect the F2$-$F0, R2$-$R0, and FullTask comparisons. Fourth, account revisions reflect both developer feedback and model updates. Participants chose when to leave no feedback, so those cases may differ from cases with feedback. FullTask and generated accounts can also differ in both content and format.

\textit{Conclusion validity}. We see five threats to conclusion validity. First, participants are the independent units of the human comparison, whereas coding blocks, crosswalk links, and request families share participants, task inputs, or patches. Second, LLM pre-review preceded expert confirmation in the sampled quality audit and could anchor those judgments. Third, the two request-audit forms shared an LLM-assisted workflow, so their agreement may overstate independent agreement; run-level implementation outcomes come from the separate ledger of criteria, probes, and static checks. Fourth, the account comparisons are retrospective. We selected cases using observed check outcomes and read the original statements because the form ratings did not distinguish versions. This selection leaves the frequency of discrepancies across all revisions unknown. Fifth, the Conan 17518 criterion was finalized after the original Luna generation. Two script versions exercised the same three checks, and replay on all 42 retained patches reproduced the archived verdicts.

\textit{External validity}. We see three threats to external validity. First, the human comparison covers 24 participants with a range of programming experience and ten selected tasks across seven Python repositories. These short tasks provide limited evidence about how teams maintain a shared understanding over successive changes, and recruitment-channel, compensation, and task-screening records are unavailable. Second, findings concern the assigned review depths and evaluated model configurations. Third, probes isolate selected behaviors under controlled dependencies, so a probe failure shows a failing call in isolation rather than in the full application.
\section{Conclusion and Future Work}
\label{sec:conclusion}

Review paid down intent debt in the task accounts, while cognitive debt remained visible in how developers applied the rules they had reviewed. Where developers identified a gap or contradiction, the next account stated the requested constraint in full in 37 of 48 cases. After two rounds of source-linked review, participants answered more questions correctly. The final accounts fully stated the relevant rule for all 24 item pairs that participants corrected and for ten of the 11 pairs they answered incorrectly twice. Overall calibration improved, yet mean confidence rose even on the 11 persistent errors.

Following requests through successive patches showed that some behaviors changed before the developer requested them. Patches also supplied details that the account omitted and failed requirements it stated. In Astropy, 25 of 42 patches passed the check for a call without arguments but rejected the two names a developer asked to supply. A concrete call gives the reviewer a way to connect understanding, intent, and implementation. The developer can predict the result, check that the account specifies the expected behavior, and run the same call on the patch.

In future work, we plan two extensions. First, to separate the effect of a request from variation between attempts, we will generate several patches from each account version and compare request-level outcomes across them. Second, to test whether concrete predictions expose misread rules, we will ask developers during review to predict the result of a requested call and compare their predictions with the behavior of the generated patch.

\backmatter

\bmhead{Acknowledgements}
This work was partially conducted during the first author's internship at Waseda University and ZGC Laboratory. We thank Prof. Eunsuk Kang for valuable feedback on this work.

\section*{Statements and Declarations}
\textit{Funding}. This research was partially supported by JSPS KAKENHI (Grant Number 25K15290).

\textit{Competing interests}. The authors declare that they have no competing interests.

\textit{Ethics approval and consent to participate}. We conducted the study at Waseda University during the first author's internship. The study lead assessed that ethics review was not required. Waseda University's guidance on research involving human participants is available at \url{https://www.waseda.jp/inst/ore/procedures/human/}. All 24 participants in the main study gave informed consent and were informed of their right to withdraw. Keystrokes, clipboard contents, and activity on unrelated sites were not collected.

\textit{Data and code availability}. This preprint contains the main article. The appendices and electronic supplement accompany the journal submission. The replication package is available at \url{https://github.com/haotian-io/CETI-replication/releases/tag/v1.1.1}. It includes selected implementation code, prompt templates, the evaluation rubric, aggregate results, coded request families, and scripts for checking the results and plotting task adherence. Refitting the participant-level model requires individual responses. We restrict access to these responses and session records to protect participant privacy. Restricted benchmark materials are excluded from the package.

\textit{Author contributions}. Haotian Liu led the study under the supervision of Jialong Li, Nianyu Li, and Mingyue Zhang.

\textit{Use of AI-assisted technologies}. AI tools were used for language editing, coding assistance, and preparation of preliminary annotations. Final analyses and judgments were made or verified by the authors.

\begingroup
\setlength{\bibsep}{2.0pt}
\setlength{\emergencystretch}{1.5em}
\bibliography{ref}
\endgroup

\end{document}